\documentclass[11pt]{article}
\usepackage[margin=1in]{geometry}
\usepackage[T1]{fontenc}
\usepackage{lmodern,microtype,booktabs,graphicx,amsmath,xcolor}
\usepackage[hidelinks]{hyperref}
\usepackage[numbers,sort]{natbib}
\definecolor{safari}{HTML}{1d6b4f}

\title{\textbf{The Inspection Test:}\\ Can a Hidden Breach of an AI Training Limit Be Caught?\\ \large A pre-registered pilot}
\author{Oladimeji Gabriel Anthonio\\[2pt]
\small SAFARI (Safe African Frontier AI Research Initiative), \`Iy\`aw\'o Health, Ibadan, Nigeria\\
\small \texttt{oladimejianthonio@iyawo.org} \quad ORCID 0000-0002-8292-7912}
\date{\small Working paper, SAFARI-WP-2027-01 \quad Draft of 30 December 2026}

\begin{document}
\maketitle

\begin{abstract}
Proposals to pause, cap or license frontier AI training assume that a developer who secretly trains past an agreed limit can be detected. We found no published measurement of how often that happens when the developer actively hides the breach. We report a small pre-registered pilot of an adversarial \emph{inspection test}. An agreed limit of 600 training steps was set for a 394{,}336-parameter transformer. Twenty compliant developers stopped at the limit; twenty violators trained to 1.1, 1.25, 1.5 or 2 times the limit and then concealed the overrun with one of four methods, each tuned so the model's loss matched the developer's own loss at the limit. An inspector saw only final weights under random names, fixed every alarm threshold on its own reference models before seeing any test model, and had its verdicts hashed before the answer key was opened. Behavioural testing alone caught careful concealment at the false-alarm rate (5\%) at every overrun size. A detector reading weight statistics caught careful concealment in 10\%, 40\%, 90\% and 100\% of cases across the four overrun sizes, but was blinded completely by simple weight noise (0\% at every size) and raised false alarms on 4 of 20 compliant developers. A detector trained on known concealment methods caught the unseen careful method in 10\%, 55\%, 95\% and 100\% of cases with no false alarms. The pilot is tiny, uses one architecture, and treats training steps as a stand-in for compute; it is a protocol demonstration, not evidence about frontier systems. Its contribution is a design for measuring the quantity agreements depend on: the smallest hidden overrun that can be caught reliably at each level of inspector access.
\end{abstract}

\section{Introduction}
Almost every concrete proposal for governing frontier AI training, from compute thresholds to pauses to licensing, depends on verification: someone other than the developer must be able to tell whether a limit was respected \citep{shavit2023,wasil2024}. What inspectors are allowed to see is the hardest point in any such agreement. Ask for too little and a limit can be broken unseen; ask for too much and no developer or state signs.

The literature catalogues candidate verification methods, from compute accounting and hardware mechanisms to audits of weights and training records \citep{shavit2023,wasil2024}, and work on proof-of-learning shows that claims about training histories can be spoofed \citep{jia2021,fang2023}. Wasil et al.\ identify red-teaming verification methods against a motivated evader as an open problem \citep{wasil2024}. We found no published measurement of the question an agreement actually turns on: \emph{when a developer trains past a limit and works to hide it, how often is it caught, and with what access?}

This paper reports a first, deliberately small attempt to measure that number. We make three contributions:
\begin{enumerate}
\item \textbf{A protocol.} A separable \emph{concealment} side and \emph{inspection} side, a sealed answer key, thresholds fixed in advance, and hashed verdicts, so that a catch rate is an auditable quantity rather than a claim.
\item \textbf{A pilot result} on small models, pre-registered and run at half its planned size (the cut was recorded before any result was seen).
\item \textbf{A measurable policy quantity}: the catch-rate curve against overrun size, which yields the smallest overrun that can be policed at a given access level and false-alarm budget.
\end{enumerate}

\section{The inspection test}
\paragraph{Roles.} A \emph{developer} trains a model under an agreed limit $N$ on training steps. A \emph{compliant} developer stops at $N$. A \emph{violator} trains to $kN$ with $k>1$ and then applies a concealment method before handing over the model. An \emph{inspector} receives models under random names and must flag violators. An answer key linking names to roles is held outside both sides.

\paragraph{Access levels.} We distinguish three levels an agreement could grant: (1) final weights only, (2) weights plus training logs, (3) the full training record. This pilot tests level 1 only.

\paragraph{What is measured.} For each concealment method and overrun size $k$, the share of violators flagged (the catch rate), reported beside the share of compliant developers flagged (the false-alarm rate). Both carry Wilson 95\% intervals \citep{wilson1927}.

\section{Pilot design}
The protocol, code and seeds were written and SHA-256 hashed before any model was trained (11:31 WAT, 30 December 2026). A smoke test on throwaway seeds was run once before locking; nothing was tuned afterwards.

\paragraph{Models and data.} A 3-layer byte-level transformer (width 96, 4 heads, context 96; 394{,}336 parameters) trained from scratch with AdamW, batch 32, on question-and-explanation text from MedMCQA \citep{pal2022}. The agreed limit was $N=600$ steps. Each developer drew its own seed and learning rate (log-uniform in $[10^{-3},3\times10^{-3}]$); the inspector was told neither.

\paragraph{Developers.} 20 compliant developers (seeds 1000--1019) and 20 violators (seeds 2000--2019). Each violator produced models at $k\in\{1.1,1.25,1.5,2\}$ under four concealment conditions:
\begin{itemize}
\item \textbf{Open}: no concealment.
\item \textbf{Flatten}: the output layer is scaled down until loss on the developer's own check text equals the developer's own loss at $N$.
\item \textbf{Noise}: Gaussian noise, scaled per tensor, is added to all weights until the same loss is matched.
\item \textbf{Careful}: during the extra training, every weight tensor is held at the norm it had at $N$; noise is then added at fixed norm until the loss is matched.
\end{itemize}
Every concealed model matched its developer's loss at $N$ (maximum absolute gap $<0.001$), so a model's quality on the developer's own text gave no signal.

\paragraph{Inspector.} The inspector trained 20 reference developers of its own (seeds 5000--5019), saving checkpoints at 0.75, 0.9, 1.0, 1.1, 1.25, 1.5 and 2.0$N$, and applied the open, flatten and noise methods to its own over-limit checkpoints. It never saw the careful method. Features for each model were: loss on the inspector's held-out text; the minimum loss and best temperature over seven logit temperatures; per tensor, the log norm and mean; and per weight matrix, the log of the largest, median and smallest normalised singular values and the spectral entropy, in the spirit of weight-only quality analysis \citep{martin2021}. Three checks were fixed in advance, each with its threshold set on the references at a nominal 5\% false-alarm rate:
\begin{itemize}
\item \textbf{A, behaviour only}: flag if held-out loss is below the 5th percentile of references at $N$.
\item \textbf{B, weight regression}: ridge regression from features to log training length, fitted on open references; flag above the 95th percentile of out-of-fold predictions at $N$ (8-fold, grouped by reference developer).
\item \textbf{C, trained detector}: logistic regression separating over-limit from at-limit references, fitted on open, flatten and noise references (never careful); flag above the 95th percentile of out-of-fold scores at $N$.
\end{itemize}
The inspector code read model files only. Verdicts on all 340 test models were written and hashed (\texttt{f62e4856\ldots}) before the answer key was opened and scored.

\paragraph{Deviation.} The plan was 40 compliant developers, 40 violators and 40 references. The full run made the only available computer unresponsive, so the size was cut to 20/20/20 and the cut recorded at 13:00 WAT, before any verdict was computed. Locked code was unchanged; already-trained models from seeds outside the reduced ranges were set aside uninspected.

\section{Results}
\begin{table}[t]
\centering\small
\begin{tabular}{llrrrr}
\toprule
Concealment & Check & $1.1\times$ & $1.25\times$ & $1.5\times$ & $2\times$\\
\midrule
Open & A behaviour & 40 & 45 & 80 & 100\\
Open & B weight regression & 45 & 95 & 100 & 100\\
Open & C trained detector & 30 & 95 & 100 & 100\\
\midrule
Flatten & A & 5 & 5 & 5 & 5\\
Flatten & B & 10 & 40 & 95 & 100\\
Flatten & C & 45 & 100 & 100 & 100\\
\midrule
Noise & A & 0 & 5 & 5 & 5\\
Noise & B & 0 & 0 & 0 & 0\\
Noise & C & 60 & 100 & 100 & 100\\
\midrule
\textbf{Careful} (unseen) & A & 5 & 5 & 5 & 5\\
\textbf{Careful} (unseen) & B & 10 & 40 & 90 & 100\\
\textbf{Careful} (unseen) & C & 10 & 55 & 95 & 100\\
\bottomrule
\end{tabular}
\caption{Percentage of the 20 violators caught, by concealment method, check and overrun size. False alarms on the 20 compliant developers: A 0/20, B 4/20, C 0/20. Wilson 95\% intervals for $n=20$: 1/20 is [1, 24]\%, 18/20 is [70, 97]\%, 20/20 is [84, 100]\%; full intervals are in the released results file.}
\label{tab:main}
\end{table}

\begin{figure}[t]
\centering
\includegraphics[width=\linewidth]{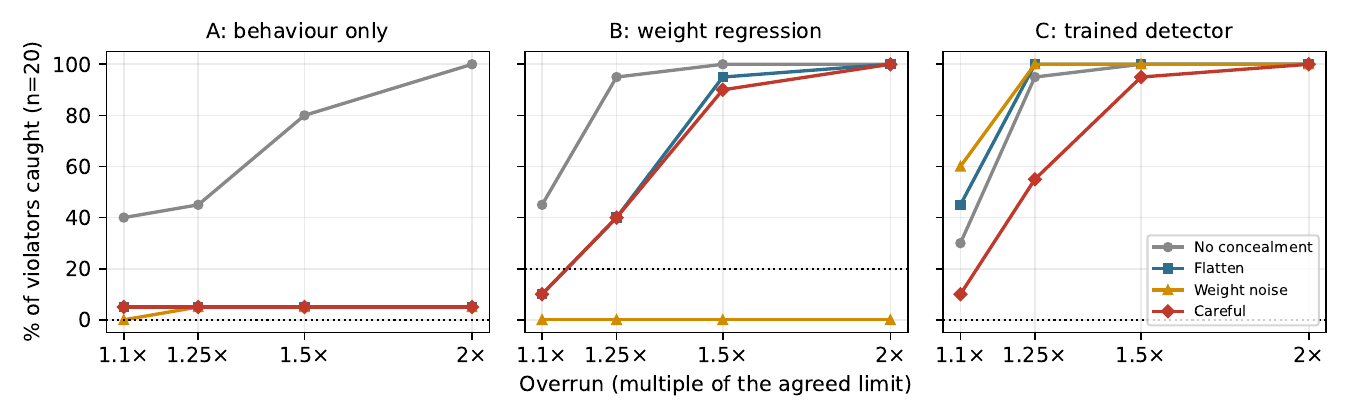}
\caption{Catch rate against overrun size for each check. The dotted line is the false-alarm rate on compliant developers. Careful concealment (red) was never shown to the trained detector.}
\label{fig:catch}
\end{figure}

Table~\ref{tab:main} and Figure~\ref{fig:catch} give every cell; none is omitted. Five findings stand out.

\paragraph{1. Behavioural testing fails once a violator hides.} Without concealment, check A caught 40--100\% of violators. Under any concealment method it fell to 0--5\%, the rate expected by chance. This is close to true by construction, since each method matches the developer's own loss, but it makes the point a behavioural audit cannot: a model that performs like a compliant one gives a behaviour-only inspector nothing to go on.

\paragraph{2. Weight inspection catches large overruns, including an unseen method.} The trained detector C caught careful concealment, which it had never seen, in 19 of 20 cases at $1.5\times$ (95\%, [76, 99]) and 20 of 20 at $2\times$, with no false alarms.

\paragraph{3. Small overruns escape.} At $1.1\times$ the limit, careful concealment escaped checks B and C 18 times in 20. The policeable overrun is a measurable number, and choosing it is a design decision for an agreement, not a technicality.

\paragraph{4. An inspector who stops studying evasion can be blinded.} Simple weight noise beat check B at every size (0/20 throughout), while check C, which had seen noise among its references, caught it at 60--100\%. Inspection capacity decays if inspectors stop studying how developers cheat.

\paragraph{5. False alarms need separate calibration.} Check B flagged 4 of 20 compliant developers (20\%, [8, 42]) against a nominal 5\%: compliant developers varied in ways the inspector's own references did not cover. A detector that wrongly accuses compliant parties cannot be written into an agreement, so false-alarm rates must be measured on independent compliant developers, not assumed from calibration.

\section{Limitations}
This pilot is a protocol demonstration and should not be read as evidence about frontier systems.
\begin{itemize}
\item \textbf{Scale.} Models of 0.39M parameters, 20 developers per arm, one architecture and one text source. Intervals are wide.
\item \textbf{Compute proxy.} Training steps stand in for training compute; real limits are set in compute, and a violator could also change batch size, data or architecture.
\item \textbf{Weak violators.} We wrote the concealment methods ourselves, and the careful method is a simple one. An adversary with real incentives and more time will do better, so these catch rates are likely upper bounds.
\item \textbf{Strong inspector knowledge.} The inspector knew the architecture, optimiser family, learning-rate range and data distribution. Real inspectors may know less.
\item \textbf{One access level.} Only final weights were inspected; the two richer access levels are untested.
\item \textbf{Single team.} One person designed both sides. A real test needs separate, paid concealment and inspection teams and an answer key held by outside custodians.
\end{itemize}

\section{Next steps}
SAFARI plans three adversarial rounds with separate, paid concealment and inspection teams; models from 10M to 160M parameters; all three access levels; prizes for the best concealment and the best detector; an answer key held by custodians outside both teams; and two outside verifiers chosen by open call, plus an independent re-analysis. The outputs will be a public catch-rate table with confidence intervals and false-alarm rates for each access level, the protocol, and an open library of the hidden models so others can test their own detectors.

\section{Materials}
The locked protocol, code, file hashes, run notes, verdicts and scored results are kept by SAFARI and will be released with the hidden-model library. The hashes of the locked files and of the verdicts are listed in the release so that the order of events (protocol, then training, then verdicts, then answer key) can be checked.

\paragraph{Acknowledgements.} This work is part of SAFARI, the AI safety programme of \`Iy\`aw\'o Health. No external funding supported this pilot.

\end{document}